\documentclass[conference]{IEEEtran}
\IEEEoverridecommandlockouts
\usepackage{cite}
\usepackage{amsmath,amssymb}
\usepackage{graphicx}
\usepackage{booktabs}
\usepackage[hidelinks,pdftitle={Market Absorption of Drug Discontinuations and the Limits of Early Warning: Evidence from Public U.S. Medicaid Data},pdfauthor={Vasu Atmakuri, Souseelya Kidambi}]{hyperref}
\makeatletter\g@addto@macro{\UrlBreaks}{\do\-\do\/}\makeatother

\usepackage{eso-pic}
\AddToShipoutPictureFG*{\AtPageUpperLeft{\put(\LenToUnit{0.6in},\LenToUnit{-0.2in}){\parbox[t]{\dimexpr\paperwidth-1.2in\relax}{\scriptsize\centering Accepted version. To appear in Proceedings of the 2027 IEEE International Conference on Semantic Computing (ICSC). The final version will be available in IEEE Xplore.\\ \copyright~2027 IEEE. Personal use of this material is permitted. Permission from IEEE must be obtained for all other uses, in any current or future media, including reprinting/republishing this material for advertising or promotional purposes, creating new collective works, for resale or redistribution to servers or lists, or reuse of any copyrighted component of this work in other works.}}}}
\begin{document}

\title{Market Absorption of Drug Discontinuations and the Limits of Early Warning: Evidence from Public U.S. Medicaid Data}

\author{\IEEEauthorblockN{Vasu Atmakuri}
\IEEEauthorblockA{\textit{Independent Researcher}\\
Dallas, TX, USA\\
athmakurivasu@gmail.com\\
ORCID: 0009-0007-5955-2466}
\and
\IEEEauthorblockN{Souseelya Kidambi}
\IEEEauthorblockA{\textit{Independent Researcher}\\
Dallas, TX, USA\\
souseelyakidambi.res@gmail.com\\
ORCID: 0009-0003-9788-8949}}

\maketitle

\begin{abstract}
Manufacturer discontinuations are a leading cause of U.S. drug shortages, yet public tools say neither which products will exit nor how much of an exit the market replaces. We link Medicaid State Drug Utilization Data (2013--2025, 44.1 million state-product-quarter rows) to Medicaid Drug Rebate Program termination records and evaluate an early-warning classifier built only from public data. It ranks next-year exits with an AUC of 0.68, and a plain logistic regression does as well as gradient boosting, but it fails on FDA ``To Be Discontinued'' notices (AUC 0.46). To measure absorption, we compare states facing the same exit in a continuous-exposure event study estimated by two-stage least squares. Incumbents replace most of the lost dispensing and new entrants about a tenth. The unreplaced share two quarters after the exit is 9.5\% (95\% CI 2.5--16.9\%) with the main baseline but 6.3\% (interval includes zero) with a baseline a year earlier, so we treat a residual gap as suggestive rather than established. FDA recalls, analyzed the same way, show no detectable gap. Code and derived data are public.
\end{abstract}


\section{Introduction}

Drug shortages in the United States are persistent and costly: about two-thirds of shortages from 2018 to 2023 involved small-molecule generics \cite{aspe2025}, and the FDA identifies weak incentives to make low-priced generics as a central driver \cite{fda2019}. Discontinuations rose 60\% in 2025, and 65\% of discontinued oral solid products were priced below one dollar per unit \cite{usp2025}. A discontinuation is a planned exit: federal law requires six months' notice for many drugs \cite{usc356c}, on the premise that warning lets the market adjust. That premise raises two questions: can exits be seen coming, and how much of the lost supply do other suppliers replace?

Shortage prediction models use proprietary or non-U.S. data \cite{pall2023,roe2025}, and studies of substitution after supply failures use private data \cite{ishitani2025}. We answer both questions with public data only. From a semantic computing perspective, the work shows how heterogeneous public healthcare records can be integrated through product-level identifiers (NDCs) and ingredient-level mappings to support reproducible predictive analytics and market-level reasoning. Concretely, the pipeline links four public U.S. sources, defines a true exit from administrative records, and evaluates an early-warning system year ahead, on held-out labelers and out of time on 2026 outcomes. We ask: \textbf{RQ1}, what can public data predict about which products will exit; \textbf{RQ2}, how much of an exit does the market replace, when and by whom; and \textbf{RQ3}, how does an unplanned loss, an FDA recall, compare?

\section{Related Work}

\noindent\textit{Shortage prediction.} Pall et al.\ predict shortages from Canadian pharmacy purchasing data with machine learning \cite{pall2023}, Roe et al.\ model shortage occurrence and duration in South Korea \cite{roe2025}, and ShortageSim simulates shortages under information asymmetry \cite{cui2026}. We predict discontinuation, which often precedes a shortage, from data any analyst can download.

\noindent\textit{Market response.} Recall disclosures cut intermediary purchases of recalled drugs while total market volume changes little \cite{ishitani2025}; during the 2022--2023 amphetamine shortage, Medicaid generic prices rose and dispensing shifted to larger manufacturers \cite{yu2026}. Generic entry depends on market size and expected profits \cite{scottmorton1999}, and the number of suppliers in U.S. generic markets has fallen \cite{conti2020}. Low generic prices predict shortages \cite{dave2018}, and reimbursement affects shortages through manufacturer incentives \cite{yurukoglu2017}.

\noindent\textit{Operations and identification.} Disruption management weighs mitigation against contingency \cite{tomlin2006}; our estimates measure the contingency the market itself provides. Our design is a continuous-exposure event study \cite{callaway2024} with share-based identification \cite{goldsmith2020,adao2019}.

\section{Data and Definitions}

\begin{figure}[t]
\centering
\includegraphics[width=\columnwidth]{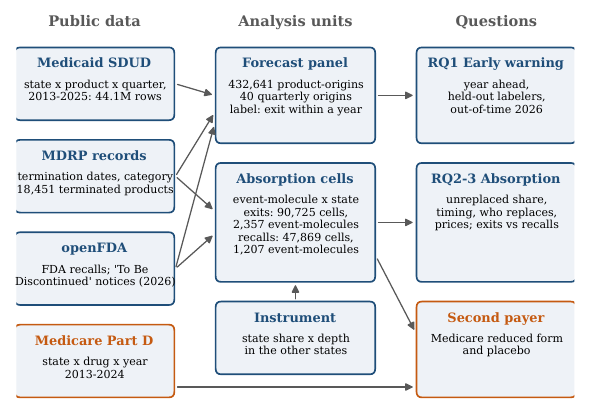}
\caption{Study design: public data sources, analysis units and research questions.}\label{fig:design}
\end{figure}

Fig.~\ref{fig:design} summarizes the pipeline.

\noindent\textit{Dispensing.} Medicaid State Drug Utilization Data (SDUD) \cite{sdud} are reduced to state, product (NDC), quarter and utilization type for 2013--2025: 44.1 million rows. Each product maps to a molecule (ingredient and unit form) and a labeler. Cells with fewer than 11 prescriptions are suppressed by CMS; we count them as zero and bound the effect.

\noindent\textit{Exits.} Medicaid Drug Rebate Program (MDRP) records \cite{mdrp} carry a termination date when a labeler ends a product. The \emph{recording quarter} is the first quarter in which that date appears. Recording is often delayed: for 6,977 true exits the median lead to the effective date is three quarters, but 16.6\% are first recorded in the quarter they take effect and 9.6\% afterwards. Labelers often replace one NDC with another, so a termination is a \emph{true exit} only when the labeler's other NDCs of the same molecule replace less than 25\% of its baseline volume (85.6\% of 8,154 eligible terminations).

\noindent\textit{Recalls.} FDA recall events (openFDA \cite{openfda}) come from our companion study \cite{kidambi2026}, which measures the recalled product's own loss; every estimate here is new and state level. Table~\ref{tab:desc} compares the two kinds of loss: they are alike in category, market size, number of suppliers and geographic spread, but a true exit removes 97\% of a product's national volume at the median and a recall 14\%.

\begin{table}[t]
\caption{The two kinds of supply loss (event-molecules with absorption cells; medians unless noted).}\label{tab:desc}
\centering\footnotesize\setlength{\tabcolsep}{3pt}
\begin{tabular}{@{}p{4.2cm}cc@{}}
\toprule
 & True exits & FDA recalls\\
\midrule
Event-molecules (with cells / in estimation) & 2,461 / 2,357 & 1,272 / 1,207\\
Generic (MDRP category N) & 76.0\% & 81.7\%\\
National depth of the loss & 0.97 & 0.14\\
Share of national loss in 3 hardest-hit states & 0.53 & 0.59\\
Labelers in the molecule & 9 & 8\\
States per event & 46 & 46.5\\
\bottomrule
\end{tabular}
\end{table}

\section{Methods}

\noindent\textit{Early warning (RQ1).} At each of 40 quarterly origins $q$ we score every product with at least 100 prescriptions per quarter and two years of history. The label is a true exit first recorded in $q+1$ to $q+4$. Features use data through $q-1$ and describe the product (volume, trend, age, price per prescription, category, form), its market (labelers, concentration, entries and exits) and its labeler. Training for each test year (2018--2024) uses only origins whose four-quarter label window closed before that year, and missing features are imputed with training-set medians. Product category and unit form are taken from the latest MDRP record; they rarely change but are not strictly point-in-time. We compare logistic regression (LR) with gradient boosting (GB); confidence intervals resample labelers.

\noindent\textit{Absorption (RQ2, RQ3).} The unit is a cell: an event-molecule $e$ (a molecule and an event quarter) in state $s$. $\Delta P_{es}$ and $\Delta M_{es}$ are the changes in the shocked product's and the molecule's prescriptions from the baseline (quarters $-8$ to $-5$, before the pre-exit decline) to quarters 1--2 after the event, as shares of baseline molecule volume. The exposure is $z_{es}=\text{share}_{es}\times\text{depth}_{e,-s}$, the product's baseline share in the state times its national loss computed from all other states. With event fixed effects $\alpha_e$, two-stage least squares gives
\begin{equation}
\Delta P_{es}=\pi z_{es}+\alpha_e+\nu_{es},\qquad \Delta M_{es}=u\,\widehat{\Delta P}_{es}+\alpha_e+\varepsilon_{es},
\end{equation}
where $u$ is the \emph{unreplaced fraction}. In plain terms: within one exit, states where the product held a larger share lose more of it; if the market fully replaced the product, their total molecule dispensing would not fall more than in other states, and $u$ would be zero. Identification comes from differences in baseline shares within an event, as in share-based designs \cite{goldsmith2020,adao2019}. CIs use 500 bootstrap draws of events; we also cluster by state, molecule and labeler. Splitting the molecule into incumbents, state entrants and new entrants gives who replaces the loss. The analysis plan was written after exploration, so all absorption results are exploratory.

\section{Results}

\begin{figure}[t]
\centering
\includegraphics[width=\columnwidth]{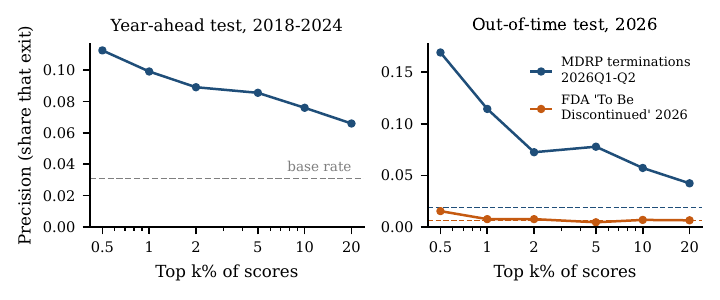}
\caption{Precision among the top $k$\% of scores. Left: year-ahead test (2018--2024). Right: out-of-time test (scores from data through 2025), against MDRP terminations recorded in 2026Q1--Q2 and FDA ``To Be Discontinued'' notices posted in 2026. Dashed lines: base rates.}\label{fig:lift}
\end{figure}

\noindent\textit{RQ1: limited early warning.} The exiting product's own decline is the first signal: it loses 45\% of its eventual loss before its termination is recorded, partly because of late recording. A model adds little to it (Table~\ref{tab:pred}). The year-ahead AUC is 0.682 for both models. GB gives slightly higher precision in the top 1\% (0.099 against 0.084), but since LR ranks as well overall, the simpler, interpretable model is sufficient; its odds ratios show higher risk for cheaper products, less concentrated markets and falling volume, as the literature on low-priced generics predicts \cite{fda2019}. Among products not already declining, the AUC is 0.652. Performance holds on held-out labelers (grouped cross-validation AUC 0.697) and is stronger one quarter ahead (0.721) than two to four quarters ahead (0.667). Predictions are well calibrated in the first nine deciles (within 0.005 of the observed rate) and too high in the top decile (0.114 against 0.076). The signal is concentrated in small products: the top 10\% of scores flags 24.7\% of exiting products but 10.4\% of their volume. In an out-of-time test, reconstructed retrospectively from data released by October 2026, the model is trained only on origins whose labels had closed by 2025Q4 and scores products from data through 2025; it ranks the 246 products whose terminations were recorded in 2026Q1--Q2 with an AUC of 0.639 [0.577, 0.702], and its top 1\% has six times the base rate (Fig.~\ref{fig:lift}), but not the 85 products on FDA's 2026 ``To Be Discontinued'' list (0.461 [0.371, 0.573]), which are more often injectables. Public data therefore warn of the typical exit, a small, cheap, declining product, and not of the FDA-notified discontinuations that advance-notice rules target.

\begin{table}[t]
\caption{Year-ahead prediction of true exits (test years 2018--2024; 319,497 product-origins, base rate 3.1\%). Out-of-time rows: scored from data through 2025.}\label{tab:pred}
\centering\footnotesize\setlength{\tabcolsep}{3pt}
\begin{tabular}{@{}lccc@{}}
\toprule
Model & AUC [95\% CI] & AP & Prec@1\%\\
\midrule
Trend only (LR) & 0.636 [0.610, 0.660] & 0.054 & 0.059\\
All features (LR) & 0.682 [0.651, 0.708] & 0.063 & 0.084\\
All features (GB) & 0.682 [0.661, 0.703] & 0.063 & 0.099\\
Out-of-time 2026, MDRP (GB) & 0.639 [0.577, 0.702] & & 0.115\\
Out-of-time 2026, FDA (GB) & 0.461 [0.371, 0.573] & & \\
\bottomrule
\end{tabular}
\end{table}

\begin{figure}[t]
\centering
\includegraphics[width=\columnwidth]{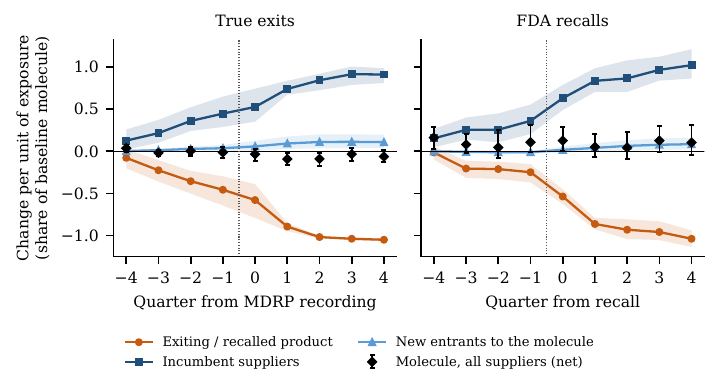}
\caption{Loss and replacement per unit of exposure, relative to baseline, with 95\% event-bootstrap bands. Left: true exits by quarter from the MDRP recording quarter. Right: FDA recalls by quarter from the recall.}\label{fig:timing}
\end{figure}

\begin{figure}[t]
\centering
\includegraphics[width=\columnwidth]{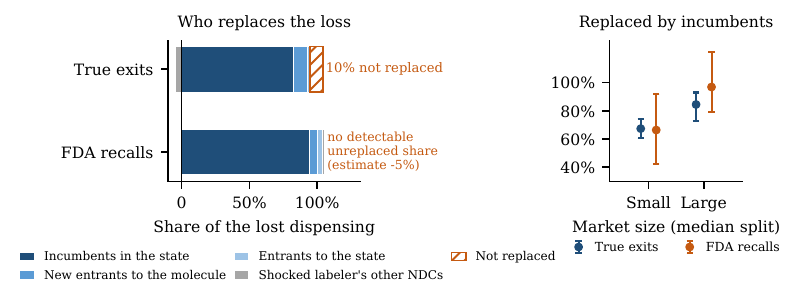}
\caption{Who replaces the lost dispensing (2SLS, same instrument). Left: share of the loss replaced by each group; the hatched part is not replaced. Right: incumbents' share in markets below and at or above median size, with 95\% CIs.}\label{fig:mech}
\end{figure}

\noindent\textit{RQ2: most of an exit is absorbed during the wind-down.} Incumbents expand almost one for one as the exiting product declines (Fig.~\ref{fig:timing}, left): by the quarter before the recording quarter they have gained 0.445 per unit of exposure against a loss of 0.457. Molecule dispensing stays flat until the recording quarter (all four pre-event coefficients include zero) and falls only after it. Incumbents replace 82.7\% [71.3, 91.1] of the lost dispensing and new entrants 10.5\% [2.7, 19.3] and state entrants 1.6\%; the exiting labeler's other products lose a further 4.4\% (Fig.~\ref{fig:mech}). Table~\ref{tab:abs} gives the unreplaced fraction. With the main baseline it is 9.5\% two quarters after the recording quarter (first-stage $F=3{,}396$), the long-horizon placebo is near zero, and no within-event permutation of state shares matches the real reduced form. The estimate is stable across clustering, weights, instrument, molecule definition, true-exit threshold and suppression, and exposure is balanced on pre-period state covariates (managed-care share and prior Medicaid growth). A denominator independent of the baseline gives a similar estimate, so division bias does not drive it. Because recording is often delayed, we also date each exit by its effective termination date instead; the estimate is unchanged (10.1\%). It is, however, sensitive to the baseline period: with a baseline a year earlier it is 6.3\% and the interval includes zero. The two estimates do not differ significantly (difference 0.042 [$-0.037$, 0.105] on identical cells), but given this sensitivity we read the evidence as \emph{suggestive} of a residual gap, with point estimates of 6.3--9.5\%, not as a stable estimate. Price effects are too imprecise to rule out sizable increases: incumbents' Medicaid amount per prescription changes by 0.163 [$-0.033$, 0.323] log points per unit of exposure, a large point estimate whose interval includes zero.

\begin{table}[t]
\caption{Unreplaced fraction of dispensing lost to true exits (2SLS; 90,725 cells, 2,357 event-molecules; 500 event-bootstrap draws).}\label{tab:abs}
\centering\footnotesize
\begin{tabular}{@{}lr@{}}
\toprule
Specification & Unreplaced [95\% CI]\\
\midrule
Main: quarters 1--2 & 0.095 [0.025, 0.169]\\
Quarters 1--4 & 0.069 [0.003, 0.144]\\
Clustered by state / molecule / labeler & 0.095, lower bound $\ge$0.020\\
Full-depth instrument & 0.104 [0.037, 0.177]\\
Unweighted & 0.102 [0.042, 0.160]\\
Ingredient level (all dosage forms) & 0.092 [0.020, 0.178]\\
True-exit threshold 10\% / 50\% & 0.096 / 0.094\\
Pre-period state covariates & 0.112 [0.038, 0.189]\\
Denominator: molecule Rx at $-12$ to $-9$ & 0.117 [0.044, 0.224]\\
Effective termination date as event & 0.101 [0.016, 0.214]\\
Suppressed cells at 10 prescriptions & 0.089 [0.004, 0.162]\\
Baseline at $-12$ to $-9$ & 0.063 [$-0.004$, 0.152]\\
\midrule
Long-horizon placebo (reduced form) & $-0.030$ [$-0.127$, 0.061]\\
Permutation of state shares & $p\le 0.002$\\
\bottomrule
\end{tabular}
\end{table}

\noindent\textit{RQ3: recalls.} Recalls are more abrupt (Fig.~\ref{fig:timing}, right) and are absorbed by incumbents with no detectable unreplaced share ($-0.053$ [$-0.257$, 0.084]; 1,207 event-molecules), consistent with evidence that market volume changes little after recalls \cite{ishitani2025}. The recall design is less clean: molecule dispensing in more exposed states already drifts upward before the recall, and with a baseline at $t-4$ to $t-1$ that nets out the drift the estimate is 0.039 [$-0.071$, 0.113]. The exit--recall difference is not significant, so we treat recalls as a benchmark only.

\noindent\textit{Boundaries.} Finer contrasts are not supported. Small markets, brand exits and high-price exits show larger point estimates of the unreplaced share, but none of these differences is significant. In annual Medicare Part D data, more exposed states show no loss of the ingredient, but at that coarse aggregation the Medicaid estimate is also imprecise, so we cannot tell whether the gap is specific to Medicaid.

\noindent\textit{Reproducibility.} One pipeline regenerates every number, table and figure from the public downloads with fixed random seeds. A rebuild of all inputs from fresh raw files reproduced the committed inputs exactly, and SHA-256 fingerprints identify the data releases analyzed, since CMS and FDA revise these files over time.

\section{Discussion and Limitations}

The market's main defense against a discontinuation is time: incumbents replace most of the loss while the product winds down, the adjustment that advance-notice rules rely on \cite{usc356c}. Whether a residual gap remains is not settled by our data. Public data flag typical exits modestly ahead, but not high-volume or FDA-notified ones. The unreplaced share is lost Medicaid dispensing of one molecule, not unmet clinical need, since patients may switch molecules. Absorption is measured in Medicaid only; MDRP terminations mark the end of rebate participation and are often recorded late; and state preferred drug list changes, which public data do not record, could bias the share-based design. Medicaid amount per prescription embeds dispensing fees, so it is not an acquisition price, and public shortage listings record current but not past shortages, so we do not link exits to shortages. Because the analysis plan followed exploration, the absorption results need independent validation, for example on new SDUD releases.

\noindent\textit{Implications.} For regulators and state Medicaid programs, the results point to where monitoring adds value. Public data already flag the typical exit, a small, cheap, declining generic, early enough for a state to check whether incumbents have capacity; the same data cannot see the high-volume and FDA-notified discontinuations, so these need manufacturer-reported data. Because most replacement comes from incumbents during the wind-down, the advance-notice period is the window in which action matters.

\noindent\textit{Future work.} Three extensions follow directly: validating the absorption estimates on SDUD releases after 2025, testing acquisition prices across molecules rather than within events, and linking exits to historical shortage listings where these become available.

\section{Conclusion}

Using public data only, an early-warning model predicts typical drug discontinuations modestly but misses FDA-notified ones, and markets absorb most of an exit during the wind-down. The evidence suggests a residual unreplaced share, with point estimates of 6.3--9.5\% that are sensitive to the baseline period.

\section*{Data and Code Availability}
All data are public \cite{sdud,mdrp,openfda}. The pipeline that regenerates every number, the data-construction steps and the derived inputs are at \url{https://github.com/vasu-atmakuri/drug-discontinuation-absorption}.


\begin{thebibliography}{00}
\bibitem{aspe2025} J. D. McGeeney, E. McAden, and A. Sertkaya, ``Analysis of drug shortages, 2018--2023,'' ASPE, U.S. Dept. of Health and Human Services, Data Brief, 2025.
\bibitem{fda2019} U.S. Food and Drug Administration, ``Drug shortages: Root causes and potential solutions,'' FDA Drug Shortages Task Force, 2019 (updated 2020).
\bibitem{usp2025} United States Pharmacopeia, ``2025 USP annual drug shortages report,'' Rockville, MD, USA, Jun. 2026.
\bibitem{usc356c} \emph{Discontinuance or Interruption in the Production of Life-Saving Drugs}, 21 U.S.C. \S~356c.
\bibitem{pall2023} R. Pall, Y. Gauthier, S. Auer, and W. Mowaswes, ``Predicting drug shortages using pharmacy data and machine learning,'' \emph{Health Care Manag. Sci.}, vol. 26, no. 3, pp. 395--411, 2023.
\bibitem{roe2025} H. S. Roe \emph{et al.}, ``Drug shortage in South Korea: Machine learning-based prediction models and analysis of duration and causal factors,'' \emph{Front. Pharmacol.}, vol. 16, Art. no. 1608843, 2026.
\bibitem{ishitani2025} C. Ishitani, ``In defense of the middleman: Quality failures in the generic pharmaceutical market,'' Ph.D. dissertation, Univ. Pennsylvania, 2025.
\bibitem{sdud} Centers for Medicare \& Medicaid Services, ``State Drug Utilization Data, 2013--2025,'' 2026.
\bibitem{mdrp} Centers for Medicare \& Medicaid Services, ``Drug products in the Medicaid Drug Rebate Program, 2014Q3--2026Q2,'' 2026.
\bibitem{openfda} U.S. Food and Drug Administration, ``openFDA bulk downloads,'' 2026. [Online]. Available: \url{https://open.fda.gov/apis/downloads}
\bibitem{kidambi2026} S. Kidambi and V. Atmakuri, ``Beyond the hazard class: Measuring and predicting Medicaid dispensing loss after FDA drug recalls,'' in \emph{Proc. CSCI'26}, Springer Nature, 2026, to appear. doi: 10.13140/RG.2.2.18370.54729.
\bibitem{cui2026} M. Cui \emph{et al.}, ``ShortageSim: Simulating drug shortages under information asymmetry,'' in \emph{Proc. AAAI Conf. Artif. Intell.}, vol. 40, 2026, pp. 38321--38330.
\bibitem{yu2026} A. Yu, R. Smart, and A. W. Mulcahy, ``Generics in Medicaid increased in price and shifted to larger manufacturers amid 2022--2023 amphetamine shortage,'' \emph{Health Aff. Sch.}, vol. 4, no. 6, 2026.
\bibitem{scottmorton1999} F. M. Scott Morton, ``Entry decisions in the generic pharmaceutical industry,'' \emph{RAND J. Econ.}, vol. 30, no. 3, pp. 421--440, 1999.
\bibitem{conti2020} R. M. Conti and E. R. Berndt, ``Four facts concerning competition in U.S. generic prescription drug markets,'' \emph{Int. J. Econ. Bus.}, vol. 27, no. 1, pp. 27--48, 2020.
\bibitem{callaway2024} B. Callaway, A. Goodman-Bacon, and P. H. C. Sant'Anna, ``Difference-in-differences with a continuous treatment,'' NBER Working Paper 32117, 2024.
\bibitem{dave2018} C. V. Dave, A. Pawar, E. R. Fox, G. Brill, and A. S. Kesselheim, ``Predictors of drug shortages and association with generic drug prices: A retrospective cohort study,'' \emph{Value Health}, vol. 21, no. 11, pp. 1286--1290, 2018.
\bibitem{yurukoglu2017} A. Yurukoglu, E. Liebman, and D. B. Ridley, ``The role of government reimbursement in drug shortages,'' \emph{Amer. Econ. J. Econ. Policy}, vol. 9, no. 2, pp. 348--382, 2017.
\bibitem{tomlin2006} B. Tomlin, ``On the value of mitigation and contingency strategies for managing supply chain disruption risks,'' \emph{Manag. Sci.}, vol. 52, no. 5, pp. 639--657, 2006.
\bibitem{goldsmith2020} P. Goldsmith-Pinkham, I. Sorkin, and H. Swift, ``Bartik instruments: What, when, why, and how,'' \emph{Amer. Econ. Rev.}, vol. 110, no. 8, pp. 2586--2624, 2020.
\bibitem{adao2019} R. Ad\~ao, M. Koles\'ar, and E. Morales, ``Shift-share designs: Theory and inference,'' \emph{Quart. J. Econ.}, vol. 134, no. 4, pp. 1949--2010, 2019.
\end{thebibliography}
\end{document}